\pdfoutput=1
\documentclass[11pt]{article}

\usepackage[margin=1in]{geometry}
\usepackage[T1]{fontenc}
\usepackage{lmodern}
\usepackage{microtype}
\usepackage{amsmath,amssymb,amsthm}
\usepackage{graphicx}
\usepackage{booktabs}
\usepackage{array}
\usepackage{placeins}
\usepackage{authblk}
\usepackage{xcolor}
\usepackage[colorlinks=true,linkcolor=blue!50!black,citecolor=blue!50!black,urlcolor=blue!50!black]{hyperref}
\usepackage{xurl}
\usepackage[capitalise,noabbrev]{cleveref}

\newtheorem{theorem}{Theorem}

\theoremstyle{remark}

\newcommand{\ket}[1]{\lvert #1 \rangle}
\newcommand{\bra}[1]{\langle #1 \rvert}
\newcommand{\ketbra}[2]{\lvert #1 \rangle\!\langle #2 \rvert}
\newcommand{\Uxor}{U_{\oplus}}
\newcommand{\Cost}{C}
\newcommand{\diag}[1]{\mathrm{diag}(#1)}

\title{Nonlinear amplitude transformations on unknown quantum states: the standard QSVT phase factors are the most expensive}
\author[1,2,3]{Jens Renders}
\author[2]{Cédric Damour}
\author[3,4]{Frédéric Cadet}
\author[1]{Jingbo Wang}
\affil[1]{Centre for Quantum Information, Simulation and Algorithms, The University of Western Australia, Perth, Australia}
\affil[2]{ENERGYLab, University of Reunion, France}
\affil[3]{University Paris City and University of Reunion, France}
\affil[4]{PEACCEL, Quantum for Biologics, Paris, France}
\date{}

\begin{document}
\maketitle

\begin{abstract}
Combining the Quantum Singular Value Transformation (QSVT) with Density Matrix Exponentiation (DME) allows nonlinear transformations of the amplitudes of unknown quantum states in the sample access model. Here, the number of copies consumed by DME depends quadratically on the magnitude of the QSVT phase factors, a cost that is not considered in common phase synthesis methods. Instead, most phase synthesis methods (including various implementations in pyqsp, PennyLane and QSPPACK) return a phase sequence that corresponds to a canonical root choice: for each root pair, the root outside of the unit circle is chosen. In this work, we present the striking observation that, for real target polynomials of odd degree, this choice is the worst possible choice in terms of the magnitudes of the phase factors. We evaluated two simple alternative choices: alternating the roots inside and outside the unit circle, which removed a median of 87\% of the excess phase magnitude with respect to the phase-optimal root choice, and the best of 8 random root choices, which removed a median of 89\% of the excess phase magnitude. In numerical experiments, we demonstrate that the phase-optimal root choice required a median of 16$\times$ fewer copies than the canonical choice at degrees 9 to 25 (up to 311$\times$).
\end{abstract}

\section{Introduction}
Nonlinear transformations of quantum amplitudes of the form
\begin{equation}
    \ket{\psi} = \sum_{j=1}^N \psi_j \ket{j} \mapsto \frac{1}{\mathcal{N}}\sum_{j=1}^N f(\psi_j)\ket{j}, \qquad \mathcal{N} = \sqrt{\sum_{j=1}^N |f(\psi_j)|^2}
\end{equation}
are a primitive for state preparation, quantum machine learning~\cite{guo2024nonlinear,rattew2023nonlinear,holmes2023nonlinear} and quantum algorithms for solving nonlinear differential equations~\cite{leyton2008nonlinear}. For example, the monomials $x^d$ provide the nonlinear terms used in the time steps of nonlinear differential equations for fluid flow, plasma hydrodynamics, the spread of diseases, and Bose--Einstein condensates~\cite{leyton2008nonlinear,lloyd2020nonlinear,liu2021efficient}. Other functions, such as $\operatorname{erf}(\beta x)$ or $\tanh(\beta x)$, are used for thresholding and as activation functions in quantum neural networks~\cite{guo2024nonlinear,rattew2023nonlinear}. In quantum Monte Carlo methods, these nonlinear transformations are used to prepare the states~\cite{mcardle2022preparation,rattew2023nonlinear} representing the probability distributions used in option pricing and financial risk analysis~\cite{woerner2019risk,stamatopoulos2020option}. The target functions in our numerical experiments (\cref{sec:numerics}) were chosen from such applications.

These transformations can be implemented efficiently using QSVT by approximating the target function $f$ by a polynomial~\cite{guo2024nonlinear,rattew2023nonlinear}. QSVT was originally proposed as a technique that transforms the singular values of an operator~\cite{gilyen2019qsvt,martyn2021grand}, but it can be applied to quantum amplitudes if a block encoding or projected unitary encoding (PUE) of $\diag{\psi}$ is available~\cite{guo2024nonlinear,rattew2023nonlinear}. In the unitary access model, this block encoding can be constructed with 3 controlled preparations and 3 controlled unpreparations of $\ket{\psi}$~\cite{rattew2023nonlinear}.

In this work, we consider the less restrictive sample access model~\cite{kimmel2017sample,wang2025samplizer}, where no knowledge about the preparation circuit is required, and no unpreparations are used. The only requirement is access to a number of copies of $\ket{\psi}$. This extends the applicability of the technique to states that are produced by a quantum experiment~\cite{huang2022learning,sarovar2023imaging,pescoller2026electrons,kannan2026algorithmic}, a non-unitary state preparation method~\cite{butterworth2026qmerge,verstraete2009dissipation,piroli2021locc}, or a black box. Amplitude transformations in this setting were suggested as a direction for future work in~\cite{rattew2023nonlinear}.

The PUE used to access $\diag{\psi}$ in this model has a simple bitwise XOR as the signal unitary~\cite{holmes2023nonlinear}, and has $e^{i2\phi\ketbra{\psi}{\psi}}$ as its QSVT phase operators. They can be implemented to precision $\epsilon$ with DME using $O(\frac{\phi^2}{\epsilon})$ copies of $\ket{\psi}$~\cite{lloyd2014qpca,kimmel2017sample,go2025sample}. This is contrary to the typical assumptions that are made in the cost analysis of QSVT. Usually, the signal operator is considered costly and the phase operators are virtually free. Here the signal operator is virtually free, and the DME phase operators determine the cost, which is proportional to the phase factors squared. For this reason, it is desirable to keep each phase factor $\phi$ small, something that is not considered in existing phase synthesis methods.

A given target polynomial does not uniquely determine a sequence of QSP phase factors~\cite{wang2022energy,lin2026survey}. There are exponentially many options in terms of its degree, and in the case of spectral factoring methods, these options are realized as different root choices~\cite{haah2019product,chao2020finding,berntson2025complementary}. In~\cite{berntson2025complementary}, the effect of the root choices on the phase factors is raised as an open question. For our purposes, they clearly matter, and we show that the canonical choice is the worst.

\paragraph{Contributions}
\begin{enumerate}
    \item The canonical root choice is proven to maximize a simple proxy for the total DME cost
    (\cref{thm:extremal,fig:catalogue}).
    \item Numerical experiments show that the phase-optimal root choice needs a median of 16$\times$ fewer copies than the canonical phase factors at degrees 9--25 (\cref{fig:channel}).
    \item On 42 real target polynomials of degree 9--21, each of the 8 tested open source phase synthesis implementations across pyqsp, PennyLane and QSPPACK returned the phase sequence corresponding to the canonical root choice or one or two root flips away from canonical (\cref{tab:solvers}).
    \item Two simple alternatives are proposed: alternating inside and outside over the roots, ordered by modulus, recovering a median of 87\% of the possible savings in phase magnitude, and selecting the best among 8 random choices, recovering a median of 89\% (\cref{tab:exhaustive}).
\end{enumerate}

\section{Nonlinear amplitude transformations in the sample access model}
To transform the amplitudes of a quantum state $\ket{\psi}$, a PUE of $\diag{\psi}$ is constructed, on which QSVT can act directly. In~\cite{rattew2023nonlinear}, the authors construct this PUE as a block encoding, using 3 controlled preparations and 3 controlled unpreparations of $\ket{\psi}$. A related PUE, with the state preparation unitary as the signal unitary and a projector that compares two copies of the index register, is used in~\cite{gilyen2019distributional}. In this paper, we instead work with a PUE of $\diag{\psi}$ that is accessible in the sample access model, given by a bitwise XOR operation with an ancilla register~\cite{holmes2023nonlinear}:
\begin{equation}
    \big(\bra{0}\otimes I\big)\,\Uxor\,\big(\ket{\psi}\otimes I\big)=\diag{\psi},
    \qquad \Uxor\ket{a}\ket{b}=\ket{a\oplus b}\ket{b}.
\end{equation}
The projectors determine the phase operators in QSVT, and in this case the projectors are
\begin{equation}
    \Pi=\ketbra{0}{0}\otimes I, \qquad \tilde\Pi=\ketbra{\psi}{\psi}\otimes I,
\end{equation}
and the QSVT circuit is given by~\cite{gilyen2019qsvt}
\begin{equation}\label{eq:circuit}
    U_\Phi=e^{i2\phi_d\Pi}\,\Uxor\,e^{i2\phi_{d-1}\tilde\Pi}\,\Uxor\cdots
    \Uxor\,e^{i2\phi_1\Pi}\,\Uxor\,e^{i2\phi_0\tilde\Pi}.
\end{equation}
The only components in this circuit that consume copies of $\ket{\psi}$ are the even-indexed phase operators $e^{i2\phi_k\tilde\Pi}$. Simplifying them yields
\begin{equation}\label{eq:gadget}
    e^{i2\phi_k\tilde\Pi}=e^{i2\phi_k\rho}\otimes I,\qquad \rho=\ketbra{\psi}{\psi},
\end{equation}
which is exactly the type of matrix exponential that DME can implement in the sample access model. DME implements the operator $e^{i\rho t}$ to additive error $\epsilon$ by consuming $4t^2/\epsilon$ copies of $\rho$~\cite{go2025sample}. In~\eqref{eq:gadget}, $t=2|\phi_k|$, so $16\phi_k^2/\epsilon_k$ copies of $\ket{\psi}$ are needed to implement one phase operator. We fix one total error budget $E$ for all phase operators and distribute it as $\epsilon_k \propto |\phi_k|$, which minimizes the total number of copies. Then, the total number of copies required to achieve error $E$ is
\begin{equation}\label{eq:copies}
    N_{\mathrm{c}} \leq \sum_k\frac{16\,\phi_k^2}{\epsilon_k}=\frac{16\,\Cost^2}{E},
\end{equation}
where
\begin{equation}\label{eq:cost}
    \Cost=\sum_{k\ \mathrm{even},\,0<k<d}|\phi_k|,\qquad \phi_k\in[-\pi/2,\pi/2).
\end{equation}
We call $C$ \emph{the summed phase}, and it is this quantity that controls the total copy cost, hence it should be kept small. We call the phase factors $\phi_k$ that contribute to it \emph{the charged phase factors}. The sum excludes $k=0$: the first phase operator acts on the input $\ket{\psi}$, which lies in the range of $\tilde\Pi$, so it only contributes the phase $e^{i2\phi_0}$, which can be moved into the final phase operator $e^{i2\phi_d\Pi}$ at no cost in copies. The phase factors are reduced to $[-\pi/2,\pi/2)$ because $\phi_k$ and $\phi_k+\pi$ give the same phase operator, as $e^{i2\pi\tilde\Pi}=I$. In general, the circuit~\eqref{eq:circuit} implements a complex polynomial, and the real target polynomial is obtained as its real part with one extra control qubit that flips the sign of every phase factor~\cite{gilyen2019qsvt}, which does not change the number of copies.

As with any non-unitary operation, the success probability of the circuit needs to be carefully considered. When the singular values of the operator to be transformed by QSVT fill $[0,1]$, the success probability of applying the transformed operator to the uniform superposition is governed by the filling fraction $\|p\|_2/\|p\|_\infty$ of the target polynomial~\cite{mcardle2022preparation,claudon2026polynomial}. However, for amplitude transformations, these values often concentrate near zero and can let the success probability decrease as $1/N$~\cite{guo2024nonlinear}. A simple remedy to this is approximating $f(x)/x$ instead of $f$, and applying that to $\ket{\psi}$ instead of the uniform superposition, which removes the dependency on $1/N$ from the success probability~\cite{rattew2023nonlinear}. For an odd $f$, however, $f(x)/x$ is even, which leads to a target polynomial of even degree that is outside the scope of this work. This consideration is independent of the root choices evaluated in this work, as they have no impact on the success probability.

\section{Root choices}\label{sec:roots}
A target polynomial $p$ does not correspond to a unique phase sequence. Instead, the number of phase sequences grows exponentially with the degree of $p$, and this can be exploited to minimize the summed phase. One realization of the exponentially many options is through a spectral factorization method. Extend $p$ to the Laurent polynomial $P(z) = p(\frac{z+z^{-1}}{2})$. Then, each Laurent polynomial $Q$ that satisfies
\begin{equation}
    P^\sharp P + Q^\sharp Q = 1, \qquad P^\sharp(z)=\overline{P(1/\bar z)},
\end{equation}
gives rise to a phase sequence by a simple recursion~\cite{haah2019product}. Each such $Q$ (called a complementary polynomial to $P$) can be found by factoring
\begin{equation}
    Q^\sharp Q = 1 - P^\sharp P \quad .
\end{equation}
The roots of $1 - P^\sharp P$ come in reciprocal pairs $\{r, 1/\bar{r}\}$, and choosing one root per pair fixes $Q$ up to sign, which gives up to $2^d$ complementary polynomials to $P$, fewer for repeated roots and because a pair and its complex conjugate are chosen together.

In this work, we restrict ourselves to the case where $p$ is real and of odd degree, which is sufficient to approximate any real odd target function, and for states with nonnegative amplitudes it covers any continuous $f$ with $f(0)=0$. In this case, the phase sequence is palindromic, and flipping each root choice leaves it unchanged. We call each root choice for which the corresponding $Q$ minimizes the summed phase a \emph{phase-optimal} root choice.

The authors of~\cite{haah2019product,berntson2025complementary} choose each root outside of the unit circle, and we will call this the \emph{canonical} root choice, because we observed that it is the choice that corresponds to the phase factors returned by almost every available phase synthesis implementation (\cref{tab:solvers}). We evaluated each solver in pyqsp 0.2.0, PennyLane 0.45 and QSPPACK at commit 7bc7b76. The solvers based on factorization always made the canonical choice. The optimization-based or fixed-point-based solvers do not explicitly make a root choice, but the phase factors returned do correspond to the canonical choice in almost every test. Only PennyLane's iterative L-BFGS solver sometimes returned a non-canonical phase sequence, which was one or two root flips away from canonical. Note that PennyLane's root-finding method uses a slightly different approach than described above: the Laurent polynomial $P$ is a one-sided extension of $p$ instead of the symmetric extension. Nevertheless, each of the tested phase sequences did correspond to the canonical root choice of this one-sided extension. The downside of this one-sided extension is that it may exceed 1 on the unit circle, in which case a complementary polynomial does not exist. This happened in 17 of the 42 tested cases, so only 25 cases are reported for this solver.

Our observation that the canonical root choice maximizes the summed phase and ultimately the DME cost is empirical (\cref{sec:numerics}). But when replacing each phase by its sine, and the sum by a geometric mean, a related quantity $S$ is obtained, which is easily shown to be maximal for the canonical root choice. It is a proxy for the DME cost, and since $\ln\sin$ is concave on $(0,\pi/2]$, it satisfies $S\le\sin(C/m)$, or equivalently $C\ge m\arcsin S$, with $m=\frac{d-1}{2}$ the number of charged phases. Therefore, a large value of the proxy $S$ forces a large summed phase $C$.

\begin{theorem}[The canonical root choice is maximal]\label{thm:extremal}
At odd degree $d$, the canonical root choice and its mirror (every root inside
the unit circle) maximize the geometric mean of the charged sines,
\[
S = \sqrt[m]{\prod\nolimits_{k\ \mathrm{even},\,0<k<d}|\sin\phi_k|},\qquad m=\frac{d-1}{2},
\]
among all root choices for a real target polynomial $p$ with $|p|<1$ on $[-1,1]$.
\end{theorem}

\begin{proof}
Let $c_d$ be the leading Chebyshev coefficient of $p$, so that $z^{\pm d}$ has
coefficient $c_d/2$ in $P$, and let $q_{\pm d}$ be the coefficients of
$z^{\pm d}$ in $Q$. The top power of $P^\sharp P+Q^\sharp Q=1$ then gives
$q_dq_{-d}=-c_d^2/4$.

In the Laurent representation~\cite{haah2019product}, the phase sequence
obtained from $Q$ is a $2\times2$ matrix $U(z)$ with entries $P$, $P^\sharp$,
$iQ$ and $iQ^\sharp$, so its $z^d$ coefficient has Frobenius norm
$(c_d^2/2+q_d^2+q_{-d}^2)^{1/2}=|q_d|+|q_{-d}|$. The same matrix is the product
$e^{i\theta_0Z}\prod_{k=1}^{d}W(z)e^{i\theta_kZ}$ with
$W(z)=z\ketbra{+}{+}+z^{-1}\ketbra{-}{-}$ and $\theta_k=\phi_k+\pi/2$ for
$0<k<d$. Its $z^d$ coefficient is
$e^{i\theta_0Z}\ketbra{+}{+}e^{i\theta_dZ}\prod_{k=1}^{d-1}\cos\theta_k$, with
Frobenius norm $\prod_{k=1}^{d-1}|\sin\phi_k|$. Defining
$t=\ln(2|q_d|/|c_d|)$, this gives
\[
\prod_{k=1}^{d-1}|\sin\phi_k|=|q_d|+|q_{-d}|=|c_d|\cosh t .
\]

Next, let $\ln M$ be the mean of $\ln|Q|$ over the unit circle, which is fixed
by $p$ because $|Q(e^{i\theta})|^2=1-p(\cos\theta)^2$ there. Jensen's formula
for $z^dQ(z)$, whose constant coefficient is $q_{-d}$, gives
$\ln|q_{-d}|=\ln M-\sum_{|r|<1}\ln(1/|r|)$, summed over the roots $r$ of $Q$
inside the unit circle, and for $z^dQ(1/z)$ it gives
$\ln|q_d|=\ln M-\sum_{|r|>1}\ln|r|$. Hence $c_d^2/(4M)\le|q_d|\le M$, so
$|t|\le\ln(2M/|c_d|)$, with equality exactly when all roots of $Q$ lie outside
the unit circle or all lie inside: for the canonical root choice and its
mirror. These two therefore maximize $\prod_{k=1}^{d-1}|\sin\phi_k|$.

Finally, at odd degree $k$ and $d-k$ have opposite parity, so the palindrome
pairs each charged phase factor with an equal uncharged one. The product of the
charged sines is then the square root of the full product, so
$S=(|c_d|\cosh t)^{1/(2m)}$, which is maximal for the same two root choices.
\end{proof}

\subsection{Numerical experiments}\label{sec:numerics}

\paragraph{Targets.} We tested 6 families of target functions: thresholds ($\operatorname{erf}(\beta x)$), linear amplification, $\sin(\tau x)$, $1/(\kappa x)$, $\arcsin(x)$ and $x^d$, with polynomial degrees from 9 to 33 for the enumeration of all root choices, and up to 81 for the simulations of the number of copies (\cref{app:targets}). Each target function was scaled to a maximum value of $0.9$ on $[-1,1]$.

\paragraph{Root choices.}
Next to the canonical and the phase-optimal root choice, we evaluated two cheap alternatives: alternating the roots (sorted by modulus) in and outside the unit circle, and the best choice of 8 random choices, where each root pair is put inside or outside the unit circle with probability $1/2$ and the choice with the smallest summed phase $\Cost$ is kept.

\begin{figure}[t]
\centering
\includegraphics[width=\linewidth]{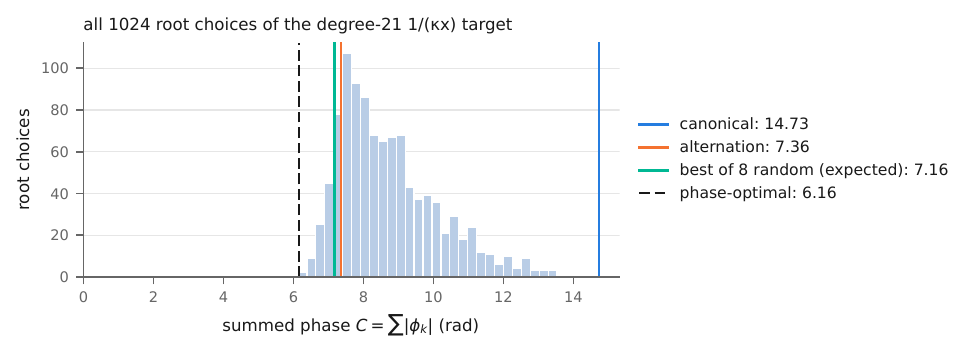}
\caption{Summed phase $\Cost$ of every root choice for the degree-21
$1/(\kappa x)$ target. The canonical root choice, returned by the standard
solvers, is the single most expensive. The vertical lines mark alternation,
the expected cost of the best of eight random root choices, and the
phase-optimal root choice.}
\label{fig:catalogue}
\end{figure}

\paragraph{Results.}
\Cref{tab:exhaustive} and \cref{fig:catalogue} show that the canonical root choice was the most expensive root choice in terms of the summed phase $C$, for each of the evaluated targets. The alternating choice removed a median of 87\% of the canonical excess over the phase-optimal root choice, at virtually no extra cost. The best of 8 random choices is slightly better at a median of 89\% saved, with a better worst case than alternation (83\% against 59\%). For the phase-optimal root choice, found by exhaustive enumeration, the reduction in summed phase corresponds to a median saving of $5.8\times$ in the copy bound~\eqref{eq:copies}.

\begin{figure}[t]
\centering
\includegraphics[width=\linewidth]{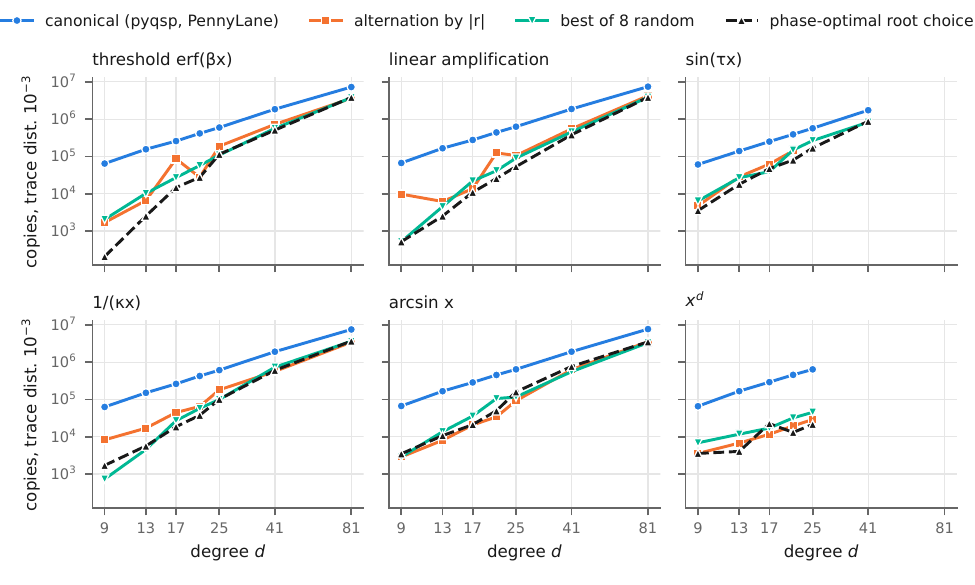}
\caption{Total copies for trace distance $10^{-3}$ of the complete protocol
(median over five random 3-qubit states), against degree. Copies are
allocated $\propto|\phi_k|$. ``Phase-optimal root choice'' is the root choice with the smallest
$\Cost$, found by exhaustive search up to $d=25$ and approximated by greedy search above. ``Best of 8 random'' is one seeded draw of eight random root choices per target, keeping the smallest $\Cost$. Missing points are targets whose roots could not be paired
($x^d$ above $d=25$, $\sin(\tau x)$ at $d=81$) and root choices that failed
validation also in extended precision (alternation for $\sin(\tau x)$ at
$d=25$ and $41$).}
\label{fig:channel}
\end{figure}

\Cref{fig:channel} shows for each target and each root choice how the number of copies required to achieve a fixed trace distance of $10^{-3}$ depends on the degree. These results are obtained by an end-to-end density matrix simulation of the complete protocol, including the extraction of the real part, for five random real 3-qubit states $\ket{\psi}$ and with the uniform superposition as input on the second register. The number of copies is the total for which the trace distance between the final state and that of the exact circuit falls below $10^{-3}$, interpolated between doublings of the total. The success probabilities of the different root choices agreed to within $3\times10^{-8}$, so the root choice changes only the number of copies per run. In these simulations, the phase-optimal root choice needs a median of $16\times$ fewer copies than the canonical one at degrees 9--25 (up to $311\times$), which exceeds the saving predicted by~\eqref{eq:copies} by a median factor of 2.5. At the same degrees, alternation and the best of 8 random choices need a median of $12.8\times$ and $9.6\times$ fewer copies than the canonical root choice, respectively. In copies, alternation therefore outperforms the best of 8 random choices, although it removes slightly less of the canonical excess in summed phase. It shows that the phase-optimal root choice is close to, but not always equal to, the best root choice in terms of copies: of the tested root choices, it needs the fewest copies in 22 of the 39 cases, and alternation or the best of 8 random choices needs fewer in the others. This is because the bound $16\Cost^2/E$ in~\eqref{eq:copies} is a worst-case upper bound, so the summed phase $C$ serves only as a proxy for how many copies are actually needed to achieve a certain error. It can also be observed that the impact of root choices is highest at low degrees. Finally, the canonical root choice was the most expensive in summed phase for all 42 targets of \cref{tab:exhaustive}, and the most expensive in copies of the tested root choices in all 39 cases of \cref{fig:channel}, in line with its proxy $S$ that is maximal according to \cref{thm:extremal}.

\begin{table}[t]
\centering
\caption{Root choices returned by standard solvers~\cite{pyqsp,pennylane,qsppack} on
42 targets of degree 9--21: the six odd families of \cref{app:targets} at
$d=9,13,17,21$, four even families at $d=10,14,18$, and six random targets.
Non-canonical PennyLane iterative outputs were one or two root flips away.}
\label{tab:solvers}
\small
\begin{tabular}{llcc}
\toprule
Solver & Laurent extension & Ran & Canonical \\
\midrule
pyqsp \texttt{laurent} (roots) & symmetric & 42 & 42 \\
pyqsp \texttt{sym\_qsp} (Newton~\cite{dong2024robust}) & symmetric & 42 & 42 \\
PennyLane \texttt{iterative} (L-BFGS) & symmetric & 42 & 20 \\
PennyLane \texttt{root-finding} (roots) & one-sided & 25 & 25 \\
QSPPACK \texttt{FPI} (fixed point~\cite{dong2024infinite}) & symmetric & 42 & 42 \\
QSPPACK \texttt{Newton} (Newton~\cite{dong2024robust}) & symmetric & 42 & 42 \\
QSPPACK \texttt{LBFGS} (L-BFGS~\cite{dong2021efficient}) & symmetric & 42 & 42 \\
QSPPACK \texttt{INFFT} (Weiss + inverse NLFT~\cite{ni2025infft}) & symmetric & 42 & 42 \\
\bottomrule
\end{tabular}
\end{table}

\begin{table}[t]
\centering
\caption{Exhaustive enumeration of the root choices at odd degree. ``Excess''
is the summed phase $\Cost$ above that of the phase-optimal root choice.
``Removed'' is the share of the canonical excess that alternation, or the best
of 8 random root choices (exact expectation over all root choices), removes.
``Copies canon./opt.'' is the copy saving $(\Cost_{\mathrm{can}}/\Cost_{\mathrm{opt}})^2$
predicted by~\eqref{eq:copies}. The last row gives the medians over all 42
targets. Root choices that failed double-precision validation, also as their
mirror, are excluded: 60--73\% of the root choices for $\sin(\tau x)$ at
$d\ge25$ and 22--47\% for $x^d$ at $d\ge29$ (including alternation at two
degrees each), and at most 6\% for the other targets.}
\label{tab:exhaustive}
\small
\setlength{\tabcolsep}{5pt}
\begin{tabular}{lcccccc}
\toprule
Family & Degrees & \shortstack{Canonical\\worst} & \shortstack{Canonical\\excess} & \shortstack{Removed by\\alternation} & \shortstack{Removed by\\best of 8} & \shortstack{Copies\\canon./opt.} \\
\midrule
threshold & 9--33 & 7/7 & 91--407\% & 60--100\% & 88--95\% & 3.7--25.7$\times$ \\
amplification & 9--33 & 7/7 & 96--304\% & 59--95\% & 87--95\% & 3.8--16.3$\times$ \\
$\sin(\tau x)$ & 9--33 & 7/7 & 64--225\% & 74--95\% & 83--94\% & 2.7--10.6$\times$ \\
$1/(\kappa x)$ & 9--33 & 7/7 & 94--284\% & 68--89\% & 87--96\% & 3.8--14.7$\times$ \\
$\arcsin x$ & 9--33 & 7/7 & 77--157\% & 68--100\% & 86--95\% & 3.1--6.6$\times$ \\
$x^d$ & 9--33 & 7/7 & 152--183\% & 94--100\% & 85--93\% & 6.3--8.0$\times$ \\
\midrule
all, median & 9--33 & 42/42 & 141\% & 87\% & 89\% & 5.8$\times$ \\
\bottomrule

\end{tabular}

\end{table}

\section{Conclusion}\label{sec:conclusion}
In the sample access model, nonlinear transformations of quantum amplitudes are possible through QSVT and DME, and the DME cost is controlled by the size of the QSVT phase factors. The canonical phase factors are for this purpose the most expensive choice, as demonstrated theoretically in terms of the geometric mean of the charged sines (\cref{thm:extremal}), and numerically in terms of the summed phase and the number of copies (\cref{sec:numerics}).

Each of the 8 tested open source phase synthesis implementations returned this canonical phase sequence, or a sequence that is one or two root flips away from it (\cref{tab:solvers}). Taking this into consideration leads to a large saving in copies consumed. A simple alternating rule or a best-of-8 random choice beats the canonical choice by a median of $12.8\times$ and $9.6\times$ fewer copies, respectively, at low extra cost (\cref{fig:channel}, degrees 9--25). The total possible saving by optimizing the root choices is at least a median of $16\times$ in copies over canonical (up to $311\times$).

Next to the root choices, there are more freedoms to exploit to minimize the DME cost. For real target polynomials, the imaginary part can be any real polynomial $g$ of the same parity with $p^2+g^2\le1$ on $[-1,1]$, as it will disappear after extracting the real part. Furthermore, the approximating polynomial within a certain tolerance is not unique. The evaluation of their impact on the summed phase and DME cost is left for further work.

Target polynomials of even degree are the subject of ongoing research. In this case, the canonical root choice still maximizes the product of all interior sines, but not the product of the charged sines. Preliminary results show that it is still close to the most expensive root choice, and that the phase-optimal root choice saves even more DME cost than at odd degree.

\paragraph{Code and data.} The code and data are available at \url{https://github.com/RendersJens/qsp-root-choice}.

\paragraph{Use of AI.} The authors used Claude Opus 5.5 (Anthropic), an AI assistant, to write and test the code for the numerical experiments, to check derivations, and to suggest and review draft text. The final text was written by the authors, who verified all content and take full responsibility for it.

\FloatBarrier
\bibliographystyle{unsrt}
\bibliography{refs}

\appendix

\section{Target families and validation}\label{app:targets}

Every target polynomial $p$ is the degree-$d$ Chebyshev interpolant of a
target function $f$ of definite parity, scaled to maximum modulus $0.9$ on
$[-1,1]$. Each sharpness family uses the largest parameter for which the
interpolant reaches accuracy $10^{-6}$. The odd target functions are
$\mathrm{erf}(\beta x)$, the linear amplification $ax$ smoothly clipped at $\pm1$,
$\sin(\tau x)$, the regularized $1/(\kappa x)$ given by
$(1-e^{-(\kappa x)^2})/(\kappa x)$, and the fixed functions $\arcsin x$ and $x^d$.

The validation chain has three steps.
\begin{itemize}
\item \emph{Each root choice.} The complementary polynomial is computed from
complex logarithms on roots of unity and one FFT, and the phases by the
recursion. The full Laurent element and the real part of the implemented
polynomial are checked to $10^{-7}$, and the palindrome to $10^{-5}$. Failures are retried in
extended precision or counted as unresolved.
\item \emph{Edge identity.} The identity in the proof of \cref{thm:extremal}
holds for every enumerated root choice to a logarithmic defect of
$1.1\times10^{-6}$, and the canonical root choice attains
$|t|=\ln(2M/|c_d|)$ to a relative $10^{-14}$ for all 42 targets.
\item \emph{Circuit convention.} A Qiskit implementation of the
circuit~\eqref{eq:circuit} agrees with the polynomial of the phase factors to
$10^{-12}$, and with the density matrix simulation used for \cref{fig:channel}.
\end{itemize}

\end{document}